\documentclass[aps,prl,reprint,superscriptaddress,nofootinbib]{revtex4-2}
\usepackage[T1]{fontenc}
\usepackage{lmodern}
\usepackage{amsmath,amssymb,bm,graphicx}
\usepackage[colorlinks=true,citecolor=blue,linkcolor=blue,urlcolor=blue]{hyperref}
\newcommand{\dd}{\mathrm d}
\newcommand{\Ecal}{\mathcal E}
\newcommand{\Tr}{\operatorname{Tr}}
\begin{document}
\title{Gravitational Parametric Instability:\\A Dynamical Route towards Quantum Gravity}
\author{Chunshan Lin}
\affiliation{Faculty of Physics, Astronomy and Applied Computer Science, Jagiellonian University, 30-348 Krakow, Poland}
\begin{abstract}
A spherical scalar oscillation in global anti-de Sitter spacetime can amplify gravitational waves through narrow parametric resonance. We derive a mass-dependent
instability band for the lowest gravitational-wave quadrupole and
confirm exponential growth numerically.   The same interaction produces graviton pairs and
entangles the gravitational field with its source. At resonance
center in a matched, regulated Einstein--scalar theory, order-one
matter--gravity entanglement develops after logarithmically many growth
times, while the gravitational excitation-energy fraction vanishes in a
weak-curvature limit.

\end{abstract}

\maketitle

\paragraph{I. Introduction.}
Two familiar notions shape our understanding of classical and quantum
gravity. First, spherical motion cannot generate gravitational radiation
in classical general relativity. Second, the need for quantum gravity is
conventionally associated with extremely high energies or large spacetime
curvatures. In this Letter, we argue that the physical
implications of these notions may be more limited than commonly appreciated.

Global anti-de Sitter (AdS) spacetime confines waves, allowing
weak interactions to act repeatedly.   Following the discovery
of weak turbulence in spherical Einstein--scalar evolution~\cite{Bizon2011},
periodic and quasiperiodic solutions and stable or long-lived initial
data have been found~\cite{Maliborski2013,Balasubramanian2014,FodorBreathers2015,DeppeFrey2015}.
Vacuum gravitational resonances and nonspherical collapse have exposed
important dynamics outside spherical symmetry~\cite{DiasHorowitzSantos2012,DiasSantos2016,Bantilan2017};
see Ref.~\cite{Evnin2021} for a review of AdS resonant dynamics.
Our question is distinct: can a spherical periodic state be
unstable to radiative gravitational perturbations?

Gravitational-wave parametric amplification has been studied in
reheating and modified gravity theories~\cite{Bassett1997,Lin:2015nda,Cai:2020ovp,Cai2024}.
Graviton emission from scalar solitons is known~\cite{Page2004,Nakayama2023};
escape prevents sustained amplification in the dilute configurations
of Ref.~\cite{Nakayama2023}. Axial gravitational waves scattering from
oscillatons can undergo resonant energy exchange and frequency
conversion~\cite{Sabani2026,Pradhan2026}. We identify an autonomous parametric instability of gravitational waves confined by the AdS boundary in minimally coupled Einstein gravity. The unstable mode is continuously connected to a vacuum gravitational normal mode in the weak-amplitude limit. The accompanying scalar perturbation feeds back on the metric and is essential to the resonance.

The instability raises a more fundamental question:
under what circumstances does the quantum nature of
gravity become indispensable? Quantum gravitational
effects are conventionally expected to become important
at Planckian energies or curvatures. At low energies,
gravitational effective field theory provides a
systematic expansion in Planck-suppressed
interactions~\cite{Donoghue1994}. Nevertheless, even
weak gravity can generate quantum entanglement, as
illustrated by recent proposals for experimental tests
of the quantum nature of gravity~\cite{Bose2017,
MarlettoVedral2017}. A dynamical instability offers
a particularly interesting possibility: exponentially
amplified gravitational fluctuations may accumulate
substantial quantum correlations with matter even
when spacetime curvature remains weak.

Here we show that the gravitational parametric
instability provides such a mechanism. Quantizing the
reciprocal interaction between the coherent scalar
oscillation and the gravitational-wave modes, we find
that matter and gravity develop order-one entanglement
after logarithmically many instability times, while
the fraction of energy transferred into gravitational
excitations remains parametrically small. Thus,
a joint quantum description of matter and geometry
becomes necessary to capture their correlations well
before gravitational back-reaction appreciably depletes
the coherent scalar oscillation.

Our results suggest a dynamical route towards quantum gravity, in which the breakdown of matter--geometry factorization is governed by the dynamical history of spacetime even at arbitrarily weak curvature.
\\

\paragraph{II. Gravitational parametric instability.}
We consider a weakly nonlinear, spherical oscillation of the
lowest scalar normal mode of global AdS (the \emph{parent} or pump).
Its nonspherical perturbations obey the coupled Einstein--scalar
system derived from the four-dimensional action
\begin{equation}
 S=\int\dd^4X\sqrt{-g}\left[
 \frac{R+6/L^2}{16\pi G}-\frac12(\nabla\phi)^2-\frac12m_s^2\phi^2
 \right],\label{eq:action}
\end{equation}
where $L$ is the AdS radius, $G$ is Newton's constant and $m_s$ is
the mass of the real scalar $\phi$.  We impose a regular center, a fixed conformal boundary metric,
reflecting gravitational boundary conditions, and fast source-free scalar
falloff~\cite{DiasSantos2013,deHaro2001}. Set $c=\hbar=1$ and
$\ell_{\rm Pl}^2=G$, where $\ell_{\rm Pl}$ is the Planck length.
For physical boundary time $T$, use $t=T/L$.
The amplitude $\epsilon$ is the first cosine coefficient of
$\psi(t,0)$ at the center, where $\psi=\sqrt{4\pi G}\phi$.
With dimensionless areal radius $y$, its leading radial profile is
$(1+y^2)^{-3/2}$ and its time dependence is a cosine.
We study masses of order $m_s L=O(\epsilon)$ so the mass correction
competes with the gravitational frequency shifts. Define the slow
time $\tau=\epsilon^2T/L$ and scaled squared mass
$\zeta=m_s^2L^2/\epsilon^2$.

In the massless AdS spectrum, the scalar fundamental and the five
real lowest polar gravitational modes ($\ell=2$) all have frequency
$3/L$. This degeneracy suggests parametric resonance, since the oscillating scalar stress modulates the geometry at twice the gravitational frequency. However, the gravitational interactions responsible for parametric amplification also shift the scalar and gravitational frequencies at the same perturbative order, potentially detuning the resonance. Solving
for the spherical parent gives its leading nonlinear frequency
\begin{equation}
 \Omega L=3+\left(\frac{\zeta}{3}+s\right)\epsilon^2+\mathcal{O}(\epsilon^4),
 \qquad s=-\frac{135}{128},\label{eq:pump}
\end{equation}
where $s$ is the  frequency shift induced by the scalar’s gravitational backreaction on its own motion.  Linearizing the coupled Einstein--scalar equations about
this periodic background yields a coupled Hill system
for the scalar and metric perturbations. In the polar
$\ell=2$ sector, the gravitational constraints leave two
physical degrees of freedom per real spherical harmonic:
a scalar perturbation and a gravitational wave.
We focus on the latter, which reduces in the vacuum AdS
limit to the lowest polar gravitational normal mode.
Projecting onto this mode and retaining the leading
resonant interactions, including the induced scalar
response, we obtain
\begin{equation}
i\partial_\tau
\begin{pmatrix}
\beta\\
\bar{\beta}
\end{pmatrix}
=
\begin{pmatrix}
D & \kappa\\
-\kappa & -D
\end{pmatrix}
\begin{pmatrix}
\beta\\
\bar{\beta}
\end{pmatrix},
\label{eq:quadrupole_eom}
\end{equation}
where $\beta$ is the complex amplitude of the gravitational
wave in the frame rotating at the scalar frequency,
and an overbar denotes complex conjugation.
The same equation applies to all five real quadrupole
components. The effective detuning $D=\alpha-s-\zeta/3$ measures the
difference between the interaction-dressed gravitational and
scalar frequencies in slow time, while $\kappa$ couples the
positive- and negative-frequency components.
Here $\alpha$ characterizes the gravitational frequency shift
induced by the oscillating scalar background.
A complete constrained calculation gives
\begin{equation}
\alpha=-\frac{63}{160},\qquad
\kappa=-\frac{9}{640}.
\label{eq:interaction_coefficients}
\end{equation}

Writing $k=|\kappa|$, we find
exponential growth for $|D|<k$. Equation~\eqref{eq:quadrupole_eom}
then gives the leading amplitude growth rate
\begin{equation}
\mu L=\epsilon^2
\sqrt{
\left(\frac{9}{640}\right)^2
-\left(\frac{423}{640}-\frac{\zeta}{3}\right)^2
}.
\label{eq:growth_rate}
\end{equation}
The principal parametric resonance band and its center $\zeta_*$ are
\begin{equation}
 \frac{621}{320}<\zeta<\frac{81}{40},\qquad
 \zeta_*=\frac{1269}{640}.\label{eq:band}
\end{equation}
At zero scalar mass, despite exact matching of the linear frequencies, gravitational backreaction generates a nonlinear detuning $D=47k$, far exceeding the pair coupling and thereby suppressing the instability. A small positive scalar mass raises the scalar oscillation frequency, compensating the nonlinear detuning and bringing the two modes into resonance. At the band center, $D=0$, the quadrupole amplitude grows as $e^{\mu T}$, with $\mu=9\epsilon^2/(640L)$. The massless protection applies only to the lowest polar gravitational quadrupole at the order considered.

The mechanism amplifies an initially nonspherical seed; it does not
break exact classical spherical symmetry spontaneously. Nor is it
merely local amplification of a passing wave: confinement permits a
normalizable gravitational mode to grow coherently in the entire cavity.

\begin{figure*}[t]
 \centering
 \includegraphics[width=\textwidth]{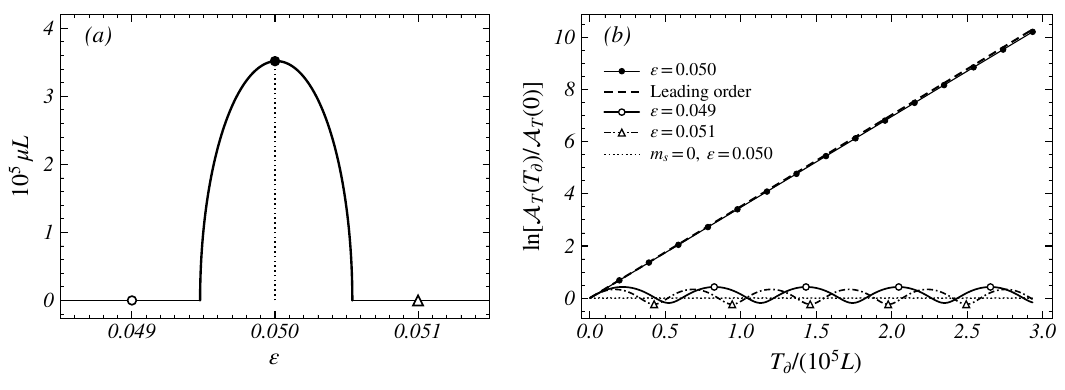}
 \caption{Gravitational resonance and physical evolution.
 (a) Leading-order band at fixed $m_s^2L^2=1269/256000$; marked
 amplitudes specify the massive runs. Finite-amplitude band-edge
 shifts are quantified in End Matter.
 (b) Boundary-stress envelope $\mathcal A_T$ at common physical
 boundary times $T_\partial=T$, with matched initial stress and its
 derivative. The in-band profile is selected by a one-period solve
 and subsequently integrated directly.}
 \label{fig:resonance}
\end{figure*}

To independently test the analytical prediction at finite amplitude,
we directly evolve the coupled linearized Einstein--scalar
equations about a numerically constructed periodic
background. We measure the boundary-stress quadrupole, a
normalizable metric observable: if $F_{2m}(t)$ is its real coefficient
($m=-2,\ldots,2$ labels real angular harmonics), the amplitude envelope
is $\mathcal A_T=[F_{2m}^2+(\partial_tF_{2m}/3)^2]^{1/2}$.
Figure~\ref{fig:resonance} shows a gain of approximately $2.74\times10^4$
at $\epsilon=0.05$ and $m_s^2L^2=1269/256000$, with an exponent within
$1\%$ of Eq.~\eqref{eq:growth_rate}. The off-resonance and massless controls
remain bounded over the measured interval. A separate Fourier Floquet eigensolve, which does not
use the growing initial profile, agrees; at decreasing amplitude the
measured rate approaches the analytical coefficient (Appendix~\ref{app:numerics}).
These finite-resolution calculations support a transverse gravitational instability invisible to
spherical evolution.

The scalar supplies the energy for this growth.  To include backreaction, we retain the scalar fundamental and the five gravitational quadrupoles, factoring out their common leading oscillation $e^{-3iT/L}$. We denote their slowly varying complex amplitudes by $a(\tau)$ and $b_j(\tau)$, respectively. The slow-time brackets are $\{a,\bar a\}=-i$ and
$\{b_j,\bar b_l\}=-i\delta_{jl}$, where $\delta_{jl}$ is the
Kronecker delta. All other independent brackets vanish. 
We set $|a|^2=1$ for the
reference pump. At leading resonant order, rotational symmetry, scalar reflection symmetry and conservation of the total mode action restrict the Hamiltonian to six independent quartic interactions. Their coefficients are fixed by the constrained Einstein--scalar dynamics and the nonlinear frequency shifts of vacuum AdS geons~\cite{FodorForgacs2017}. The resulting dimensionless Hamiltonian is 
\begin{align}
 h={}&\frac{\zeta}{3}I+\frac{s}{2}I^2+\alpha IN
 +\frac{\kappa}{2}(\bar a^2\Sigma+a^2\bar\Sigma)\nonumber\\
 &+\frac{u}{2}N^2+\frac{v}{2}|\Sigma|^2+\frac{w}{2}\mathbf J^2.
 \label{eq:h}
\end{align}
Here $I=|a|^2$ and $N=\sum_j|b_j|^2$ are the scalar and gravitational
actions, $\Sigma=\sum_jb_j^2$ is the rotationally invariant pair amplitude,
and $\mathbf J$ is the angular momentum carried by the spin-two
multiplet. The terms proportional to $s$, $\alpha$ and $\kappa$
describe the scalar self-shift, the gravitational frequency shift
due to the parent, and reciprocal pair conversion, respectively. The remaining self-interactions $u,v,w$ follow from geon
frequency data~\cite{FodorForgacs2017} (Appendix~\ref{app:conversion}).  Linearizing about
$a=e^{-i(\zeta/3+s)\tau}$ and removing this phase from $b_j$
recovers Eq.~\eqref{eq:quadrupole_eom}. As the pump loses action,
the frequencies shift and the system detunes. Conservation of $h$
and $I+N$ then limits conversion and allows energy to return to the
scalar (Appendix~\ref{app:conversion}).
\\

\paragraph{III. Dynamical quantum breaking.}
The gravitational vacuum
has a vanishing mean quadrupole but nonzero fluctuations in the
quadrature that grows. How soon does the scalar become appreciably
entangled with gravity, and how much energy has it lost by then?

\begin{figure*}[t]
 \centering
 \includegraphics[width=\textwidth]{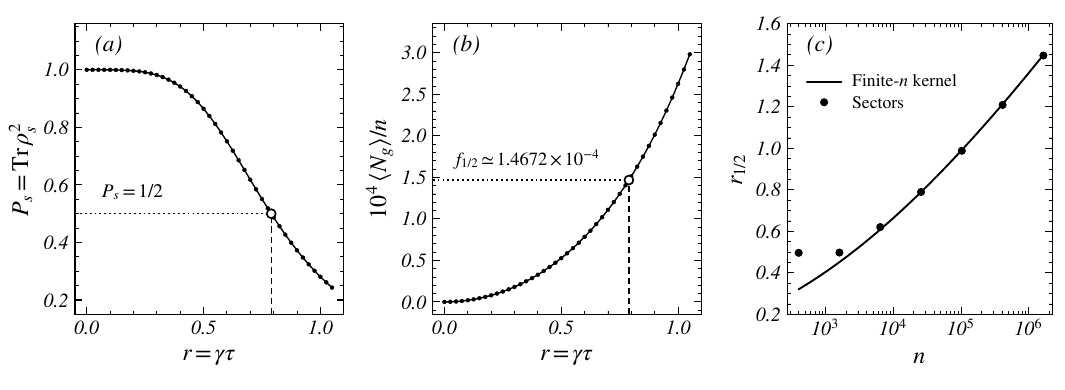}
 \caption{Entanglement before macroscopic conversion in the retained model.
 All panels use the coherent/vacuum preparation at $D=0$;
 panels (a,b) have $n=25{,}600$.
 The dimensionless gain time is $r=\gamma\tau=\mu T$, where
 $\gamma=\sqrt{k^2-D^2}$ is the leading slow-time growth exponent.
 Panels (a,b) show $P_s=\Tr\rho_s^2$, where $\rho_s$ is the retained
 scalar's reduced density matrix, and the converted fraction
 $\langle N_g\rangle/n$, with $N_g=\sum_jB_j^\dagger B_j$.
 At the first half-purity time $r_{1/2}$ this fraction is
 $f_{1/2}=1.46721\times10^{-4}$.
 Dots are coherent-sector calculations, joined as guides.
 Panel (c) compares first half-purity times with the parameter-free
 finite-$n$ conditional kernel defined in End Matter. The two-log
 asymptote is a separate limiting result. These calculations do not
 supply a finite-$n$ error certificate for physical quantum matching.}
 \label{fig:quantum}
\end{figure*}

Quantize Eq.~\eqref{eq:h} with scalar and gravitational annihilation
operators $A,B_j$ obeying $[A,A^\dagger]=1$ and
$[B_j,B_l^\dagger]=\delta_{jl}$. Independent modes commute.
Prepare the scalar fundamental in a coherent state of mean occupation
$n$ and all other modes in vacuum. The slow-time generator,
normal ordered in the free vacuum, and the reference occupation are
\begin{equation}
 \mathsf H=n{:}h(A/\sqrt n,B_j/\sqrt n){:},\qquad
 n=\frac{3\pi\epsilon^2L^2}{64\ell_{\rm Pl}^2}.
 \label{eq:n}
\end{equation}
All number sectors evolve with the same mass and boundary clock.

The term $\frac{\kappa}{2n}A^2\sum_j(B_j^\dagger)^2$ converts
two scalar quanta into a graviton pair of zero total angular
momentum. Its adjoint reverses the process. If we prescribe the
pump classically at band center, the two principal quadratures
of each mode scale as $e^{\pm r}$ in the linear approximation,
where $r=\mu T$. This squeezing generates a total mean graviton
occupation $5\sinh^2 r$ from vacuum.

Particle production alone cannot tell us how entangled the
source is with the radiation. A prescribed pump has no quantum
state to entangle. Even for a quantum pump, the annihilation of
two quanta leaves an ideal coherent state unchanged up to
normalization, since $A^2|\sqrt n\rangle=n|\sqrt n\rangle$.

The subsystem choice matters in gravity. We solve the
constraints with fixed boundary sources and use the scalar
and radiative gravitational AdS mode pairs as canonical
coordinates at the vacuum. We extend them locally by the
radial Moser construction for the pulled-back symplectic
form. The constrained metric components have no independent
oscillators. We fix this split before any transformation that
mixes matter and radiation.

We quantify entanglement by tracing the pure joint state
$|\Psi\rangle$ over all radiative gravitational modes in this partition. The reduced state of all scalar
modes and its purity are
\begin{equation}
 \rho_M=\Tr_G\!\left(|\Psi\rangle\langle\Psi|\right),\qquad P_M=\Tr\rho_M^2.
 \label{eq:purity}
\end{equation}
For a pure joint state, $P_M=1$ precisely when matter and
gravity factorize, as they do initially. Keeping all scalar
modes excludes purity loss due solely to entanglement among them. A canonical redefinition mixing the two factors can change
this purity. 
We define the quantum breaking time $T_{\rm QB}$ as the first
time $1-P_M=p$, with $0<p<1$ fixed independently of $n$.

Why does purity fall? Reciprocal evolution correlates the
pump with the intensity of the amplified fluctuations. The
relevant variable is the sum of the squared growing quadratures.
In the retained model, after removing each subsystem's local
evolution, the scalar states conditioned on this intensity are
coherent to leading order. Two such states separated by $\Delta$ in complex
amplitude have squared overlap $e^{-|\Delta|^2}$. The leading
scalar purity is the average of this quantity over two
independent draws from the intensity distribution. A separation
of order unity in vacuum units can therefore reduce purity
appreciably even for a pump of amplitude $\sqrt n$.

To estimate $\Delta$, expand Eq.~\eqref{eq:n} about the coherent
amplitude. Replacing one factor of $\sqrt n$ in the pair
interaction by a scalar fluctuation introduces a relative
factor $1/\sqrt n$. The growing gravitational quadrature enters
twice, giving $e^{2r}$. Moreover, the pump frequency depends on its action through $sI$.
A fluctuation $\delta I$ therefore builds up a relative phase of
magnitude $|s\,\delta I|\tau$. This phase shear preserves purity
on its own but enhances the conditional displacement produced by
the interaction. At large gain, Eq.~\eqref{eq:em-displacement}
gives a typical separation of order $r e^{2r}/\sqrt n$. Setting
this scale to unity suggests $2r+\log r=\tfrac12\log n+O(1)$.

To establish the first crossing we evaluate the overlap average
without expanding in $\Delta$ and control the state error uniformly
through onset (Appendix~\ref{app:quantum}). We match the
resonant dynamics to the constrained Einstein--scalar theory
with a fixed spectral cutoff
$\omega L\le\Lambda$, retaining complete angular multiplets of
physical modes with massless-reference frequency $\omega$. We restrict the constrained action to these modes and
match five resonant
quartic coefficients to the tree-level Einstein--scalar
amplitudes, including virtual modes above the cutoff.
The other interactions remain in the comparison.
We project the initial product state onto separate matter
and gravity occupation cutoffs. At band center a sufficient joint
limit at fixed $\Lambda\ge9$ is
\begin{equation}
 \epsilon=n^{-6},\qquad
 \frac{G}{L^2}=\frac{3\pi}{64}n^{-13},\qquad n\longrightarrow\infty,
 \label{eq:sequence}
\end{equation}
with $m_s^2L^2=\zeta_*\epsilon^2$. The norm difference between the
physical state and the embedded resonant state, up to a global
phase, is $O_\Lambda(1/\log n)$ uniformly through onset.
The constant may depend on $\Lambda$. The exponent six is a conservative choice. It reduces
the accumulated error from the cubic and quartic normal-form
transformations to $O_\Lambda(n^{-2}\log n)$, smaller than the
bound on the contributions of other modes.

In this limit the first crossing satisfies
\begin{equation}
 \mu T_{\rm QB}=\frac14\log n-\frac12\log\log n+x_p+o(1),
 \label{eq:qb}
\end{equation}
where $\mu=k\epsilon^2/L$, all logarithms are natural and the
finite offset $x_p$ is fixed by the purity threshold. The
competition between $e^{2r}$ and $\sqrt n$ fixes the coefficient
$1/4$ of $\log n$. The additional factor $r$ from phase shear
gives the negative log--log correction. The remainder vanishes
along Eq.~\eqref{eq:sequence} at fixed cutoff.

At this time the gravitational energy fraction obeys
\begin{equation}
 \frac{\langle\hat E_G^{(0)}\rangle}{E}
 =O_\Lambda\!\left(\frac1{\log^2 n}\right)\longrightarrow0.
 \label{eq:physical-fraction}
\end{equation}
Here $\hat E_G^{(0)}$ is the normal-ordered quadratic energy of
all regulated gravitational modes and $E$ the total vacuum-subtracted
energy, with $EL\simeq 3n$. Curvature in Planck units remains
small along Eq.~\eqref{eq:sequence}.

For $n=25{,}600$ in the retained model (Fig.~\ref{fig:quantum}),
the scalar purity first reaches $1/2$ at a graviton occupation
fraction of $1.47\times10^{-4}$. Its first peak occurs later,
at about $4\%$. Selected energy observables still agree with
classical-statistical predictions after factorization fails. Purity loss alone does not establish failure of the
semiclassical Einstein equation.

Logarithmic breaking times arise in
condensates~\cite{VardiAnglin2001,KovtunZantedeschi2022} and have
been proposed for gravitational
backgrounds~\cite{DvaliGomezZell2017,MichelZell2023}. Pump
entanglement has optical analogs~\cite{Chinni2024,Singh2026}.
The perturbative purity deficit of Th\'eriault and
Zahariade~\cite{Theriault2026} suggests a quarter-logarithmic
scale for coupled oscillators. By keeping the full conditional
overlap we can follow an order-one loss of purity, locate its
first crossing and resolve the shear correction. The state
estimate in Appendix~\ref{app:quantum} transfers this result
to the matched gravitational theory. Related settings include a gravitational-wave
pump with electromagnetic daughters~\cite{Shojaei2026} and cosmological
decoherence~\cite{Burgess2026}.

Holographically, the spherical parent excites a scalar primary
homogeneously on the boundary sphere. With fixed sources its
stress is stationary and isotropic. A classical seed produces
growing anisotropic stress~\cite{deHaro2001}. In the rotationally
invariant quantum state the mean stress quadrupole vanishes,
yet the variance of its growing, angularly and temporally
smeared quadrature scales as $e^{2\mu T}$ during linear
amplification. This variance alone cannot diagnose entanglement.
Appendix~\ref{app:quantum} gives the minimal-model breaking
time in boundary variables~\cite{Myers2011}.
\\

\paragraph{IV. Conclusions.}

A spherical oscillation in AdS can persist under radial evolution
and still amplify gravitational quadrupoles. A small positive
scalar mass can offset the nonlinear detuning that suppresses
this instability at zero mass. The gravitational interaction that amplifies classical quadrupoles
can also amplify quantum correlations.  In the specified regulated theory, matter--gravity state factorization breaks after logarithmically many growth times while the gravitational excitation-energy fraction vanishes.

These findings extend the AdS stability question beyond radial
persistence and turbulent transfer: stability also requires the
absence of growing transverse perturbations of coherent configurations.
For quantum gravity, the example demonstrates that low local
curvature and small energy transfer do not by themselves guarantee
weak matter--geometry correlations. Yet selected energy observables
can remain approximately classical. Classicality must be assessed
for a specified state, observable, and duration. 

The results motivate transverse stability tests of other proposed
AdS stability islands, microscopic CFT calculations of the relevant
stress correlations, and nonlinear studies of competing modes,
back-conversion and entanglement redistribution. Extending the
physical quantum result beyond resonance center and a fixed regulator
would establish its wider domain. Analogous effects may occur beyond
AdS in long-lived self-gravitating systems wherever gain can overcome
leakage and detuning within the parent's lifetime. These directions
ask how long a weakly curved spacetime remains adequately classical,
as well as how strongly it is curved.
\\

\paragraph{AI Use Disclosure}
ChatGPT was used under the author's direction in developing analytical derivations, implementing numerical calculations,  reviewing the literature, preparing figures, and drafting the preliminary manuscript. The author takes full responsibility for the scientific content and conclusions of this work.

\paragraph{Acknowledgement}
The author would like to thank R. Janik,  M. Sasaki, Y. Wang and G. Zahariade for useful discussion. This work was supported by the grant No. UMO-2021/42/E/ST9/00260 from the National Science Centre, Poland.

\clearpage
\appendix
\setcounter{secnumdepth}{1}

\section{Constrained gravitational interaction}
\label{app:interaction}
The scalar pump and polar quadrupole both oscillate at
$3/L$ to leading order. Their product drives a scalar
quadrupole at $\nu=\omega L=0,6$, outside the massless
spectrum $5+2q$ ($q=0,1,\ldots$).
Let $y$ be the dimensionless areal radius and $F=1+y^2$.
In Regge--Wheeler gauge we factor out $L^2 Y_{2m}e^{-3it}$
with $\int|Y_{2m}|^2\dd\Omega=1$. The metric mode has
$(h_{tt},h_{ty},h_{yy},h_{AB})=(FH,-iW,H/F,y^2K\gamma_{AB})$,
where $\gamma_{AB}$ is the unit sphere metric and
$(H,W,K)=6y^2 F^{-5/2}(1-y^2,2y,F)$. The induced
scalar obeys
\begin{equation*}
 \left[-\frac{F}{y^2}\partial_y(y^2F\partial_y)
       +\frac{6F}{y^2}-\nu^2\right]\chi_\nu=S_\nu .
\end{equation*}
For $S_0=36y^2(y^4-10y^2+5)/F^4$, set
$J_s(y)=9(y^4-6y^2+1)/F^4$. The regular, source-free static
solution $\chi_0$ and its return overlap $I_0$ are
\begin{align}
 \chi_0(y)&=\frac1{y^3}\int_0^y
 \frac{\xi^4J_s(\xi)}{1+\xi^2}\,\dd\xi,\nonumber\\
 I_0&=\int_0^\infty\frac{y^4J_s(y)^2}{F}\,\dd y
 =\frac{567\pi}{1024}.\label{eq:em-return}
\end{align}
At $\nu=6$, $S_6=36y^2/F^2$ gives $\chi_6=-9y^2/F^3$.
Both return amplitudes $I_\nu=\int_0^\infty y^2\chi_\nu S_\nu\,\dd y/F$
use the full radial inverse. In particular $I_6=-243\pi/128$.

Contracting the mixed Ricci variation with the trace-reversed
conjugate mode gives $J_D=-3645\pi/1024$
from the static metric. Half the cosine coefficient gives
\begin{equation*}
 J_P=-\frac{81}{2}\int_0^\infty
 \frac{y^6(8y^6-47y^4-6y^2+17)}{F^9}\,\dd y .
\end{equation*}
This gives $J_P=243\pi/512$. Within the resonant pair, the
static response feeds both frequency signs, whereas
$\chi_6$ feeds only the original sign. With the canonical
normalization $D_g=-72\int_0^\infty y^6(y^2-11)F^{-5}\dd y
=45\pi/8$, the projections give
\begin{equation}
 \alpha=\frac{J_D-I_0-I_6}{D_g},\qquad
 \kappa=\frac{J_P-I_0}{D_g}.\label{eq:em-projections}
\end{equation}
Hence $640\alpha=-405-63+216=-252$ and
$640\kappa=54-63=-9$. Both the direct metric term and
the induced scalar response are required. Only their
consistently normalized sums are gauge invariant.

\emph{Outputs at $\omega L=9$.} For two pump quanta and a
quadrupole, the direct and scalar-return projections on the
polar overtone vanish separately. For the three-pump
channel set $y=\tan x$, $f=\cos^3x$, $w_x=\tan^2x$ and
$b_2=3\cos^6x(2-\cos^2x)/8$. The two terms in the source
$-27b_2 f/2+(w_x b_2 f')'/(2w_x)$ project onto
$fP_3^{(1/2,3/2)}(\cos2x)$ with weight $w_x$, giving
$+567\pi/2^{21}$ and $-567\pi/2^{21}$. Thus the scalar output
also vanishes at this order.

\section{First conversion maximum}
\label{app:conversion}
In Eq.~\eqref{eq:h} the purely gravitational terms are
\begin{equation}
 h_g=\tfrac12(uN^2+v|\Sigma|^2+w\mathbf J^2),
 \label{eq:hg}
\end{equation}
where $J_\nu=b^\dagger\mathsf L_\nu b$ for spin-two generators
$\mathsf L_\nu$. Write the geon frequency~\cite{FodorForgacs2017} as
$\omega L=3[1+\widehat\omega_2 GE/L+\cdots]$. With $EL=3I_{\rm can}$
for canonical action $I_{\rm can}$ at leading order, the slopes
$9(3\pi/64)\widehat\omega_2$ equal $u+v$ for a standing wave, $u$
for $\Sigma=0$ and $\mathbf J=0$, and $u+m^2w$ for pure
$m=1,2$ waves. They give
$(u,v,w)=(-731/4480,-7/64,-677/13440)$.

At $D=0$ set $I+N=1$. Take a standing wave on the
growing branch and let its initial amplitude tend to zero. Then $\mathbf J=0$, $|\Sigma|=N$, and for
$N>0$ conservation of $h$ gives $CN/2+\kappa(1-N)\cos2\theta=0$,
where $\theta$ is the wave phase relative to the pump and
$C=s+u+v-2\alpha=-1209/2240$. Eliminating $\theta$ from
$\partial_\tau N=-2\kappa N(1-N)\sin2\theta$ gives the evolution
and its first positive turning point,
\begin{align}
 (\partial_\tau N)^2&=N^2[4k^2(1-N)^2-C^2N^2],\label{eq:em-turn}\\
 f_{\max}&=\frac{k}{k-C/2}=\frac{21}{424}\simeq4.95\%.
 \label{eq:ceiling}
\end{align}
Here $f=N$ is the gravitational energy fraction at leading
order in the retained model for this seed limit.

\section{Numerical checks and band shifts}
\label{app:numerics}
A one-period map selects the growing mode. We then
evolve the coupled linear perturbations by eighth-order
Runge--Kutta with 12 radial modes per channel. We
reconstruct the stress from metric derivatives. The gain
in Fig.~\ref{fig:resonance} reaches $27390.68$ at $T/L=293311.8758$.
A shorter run with the rebuilt system gives a gain of
$21.44277$ at $T/L=87993.5627$. A Fourier Floquet solve shares the
spatial operator but uses no seed or period map. With 48
variables per harmonic, both $|\ell_t|\le5$ and $|\ell_t|\le9$ give
$\mu_{\rm num}L=3.48365\times10^{-5}$.

At fixed $\zeta=\zeta_*$, the scaled rates $\mu_{\rm num}L/\epsilon^2$ are
$0.01393460$, $0.01404722$, and $0.01405972$ for
$\epsilon=0.05$, $0.025$, and $0.0125$, approaching $9/640$.
At fixed $m_s^2L^2=1269/256000$, the numerical band
edges are approximately $0.0494197$ and $0.0504779$,
both below the leading edges $0.0494764$ and $0.0505406$
by $5$--$6\%$ of the leading width. A detuning correction
shifts an edge linearly but affects the central rate
quadratically.

Over 568 samples, the maximum stress change relative to
the envelope is $1.33\times10^{-5}$ for 8 to 12 radial modes
with compatible preparations, $4.08\times10^{-9}$ for parent
orders 16 to 20 at 8 modes and $1.05\times10^{-10}$ on halving
the time step. Relative to its initial infinity norm the
symplectic-current matrix drifts by $5.08\times10^{-5}$ and
$3.10\times10^{-5}$ at 8 and 12 modes. These checks do not
provide a certified continuum error bound.

\clearpage
\section{Quantum breaking at fixed cutoff}
\label{app:quantum}
\emph{Conditional displacement.} At $D=0$, set $r=k\tau=\mu T$.
Rotate the pair coupling to $+k$ and write $A=\sqrt n+c$,
$c=(q_s+ip_s)/\sqrt2$ in the pump frame. The quadratic
flow sends $p_s$ to $p_s-2s\tau q_s$ and $X_j$ to $e^rX_j$.
For $\mathcal Q_g=\sum_{j=1}^5 X_j^2$ the growing cubic in the
interaction picture of Eq.~\eqref{eq:n} is
\begin{equation*}
 H_{3,I}^{\rm grow}=\frac{e^{2r}}{\sqrt{2n}}
 \big[(\alpha+2sr)q_s-kp_s\big]\mathcal Q_g .
\end{equation*}
It displaces the pump by $d_n\mathcal Q_g$. Integrating
$\partial_r d_n=-e^{2r}[1+i(\alpha+2sr)/k]/(2\sqrt n)$ from
$d_n(0)=0$ gives
\begin{equation}
 d_n(r)=
 \frac{-(e^{2r}-1)
 +i[150r e^{2r}-47(e^{2r}-1)]}{4\sqrt n}.
 \label{eq:em-displacement}
\end{equation}
The unequal-time commutator and $(u+v)e^{4r}\mathcal Q_g^2/(8n)$
generate $e^{i\chi_n\mathcal Q_g^2}$ with
$\chi_n=[-73(e^{4r}-1)/42+75r e^{2r}/8]/n$.
This gravitational phase cancels in the scalar purity.

\emph{Purity.} The five independent $X_j$ have vacuum variance
$1/2$, so $\mathcal Q_g\sim{\rm Gamma}(5/2,1)$. For independent
draws $Q,Q'$, averaging $e^{-|d_n|^2(Q-Q')^2}$ gives
$\Phi_5(|d_n|^2)$. Fourier transformation using
$|\mathbb E e^{i\xi Q}|^2=(1+\xi^2)^{-5/2}$ yields
\begin{equation}
 \Phi_5(\eta)=\frac{2}{\sqrt\pi}
 \int_0^\infty
 \frac{e^{-z^2}}{(1+4\eta z^2)^{5/2}}\,\dd z,\qquad \eta\ge0.
 \label{eq:em-kernel}
\end{equation}
Let $r_0=\tfrac14\log n-\tfrac12\log\log n$ and $R=r_0+x_{\rm end}$
for fixed $x_{\rm end}$. On $[0,R]$, $d_n$ and $\chi_n$ are bounded.
The transformed quadratures are polynomials of degree
at most three with bounded vacuum moments. Since
$c^\dagger(c+c^\dagger)c$ has at most two shear factors, the
residual cubics and quartics integrate to $O((1+R)^3/\sqrt n)$
and $O([(1+R)^5+(1+R)^2e^{2R}]/n)$, respectively. Thus
$P_s=\Phi_5(|d_n|^2)+O(\log^3 n/\sqrt n)$ uniformly on
$[0,R]$. Since $e^{2r_0}=\sqrt n/\log n$, Eq.~\eqref{eq:em-displacement} gives
$|d_n(r_0+x)|^2\to s^2e^{4x}/(64k^2)$ and hence
\begin{equation}
 x_p=\frac14\log\frac{64k^2\eta_p}{s^2},
 \qquad \Phi_5(\eta_p)=1-p .
 \label{eq:em-offset}
\end{equation}
For $p=1/2$, $\eta_p=0.377458$ and $x_p=-1.36260$.

\emph{Physical matching.} Solve the York constraints at fixed
sources. Bound both occupations $Q_M,Q_G$ by $J=\lceil2n\rceil+12$.
For massless $K_0$, $g=G/L^2$ and $M^2=m_s^2L^2$,
the fast generator with Weyl-ordered interactions is
\begin{equation*}
 K=K_0+M^2 V_2+\sqrt g\,V_3+gV_4+\cdots .
\end{equation*}
Parity excludes cubic resonances. Solve $[T_3,K_0]=-V_3$.
At the next step average $V_4+[T_3,V_3]/2+(M^2/g)V_2$
over the free period and eliminate its oscillatory part.
The fundamental shift $M^2/3$ gives $\zeta_*/3$ in slow time.
Since $M^2/g=O(n)$ and $\|V_2\|=O_\Lambda(n)$, eliminating
the oscillatory mass term costs $O_\Lambda(gn^2)$ in norm.
Multiply the quartic average by $3\pi/64$.
For $s,\alpha,\kappa$ and the two zeros in Appendix~\ref{app:interaction}, add the
full tree value minus the projected coefficient.

\emph{State error.} The lowest shell is closed under
$2\to2$ scattering since $\omega L\ge3$. The remaining
$3\to1$ inputs are $AB_iB_j$ and $B_iB_jB_l$. At fixed retained
occupation $q$, the singlet matrix element for $N\to N+2$
gravitons has modulus at most $kq(N+7/2)/(2n)$. For $f=(N+6)^j$,
$j=1,\ldots,4$, set $\Delta_\pm f=\pm[f(N\pm2)-f(N)]$.
Expansion gives
$(N+7/2)\Delta_+ f+(N+3/2)\Delta_- f\le4jf$.
Thus $2|ab|\le|a|^2+|b|^2$ for adjacent amplitudes gives
$\partial_r\langle f\rangle_q\le(2jq/n)\langle f\rangle_q$ and
$\langle f\rangle_q\le6^j e^{2jqr/n}$.

Normalize $\Psi_{\rm ret}$ on $q\le q_*=\lceil n+\sqrt n\log n\rceil$.
The Poisson tail is superpolynomially small. Since
$\|AB_iB_j\Psi_{\rm ret}\|^2\le q_*\langle N_g^2\rangle=O(ne^{4r})$,
the leading spectator bound follows by unitarity,
\begin{equation*}
 \frac1n\int_0^{R/k}\!\!\|AB_iB_j\Psi_{\rm ret}\|\,\dd\tau
 =O\!\left(\frac{e^{2R}}{\sqrt n}\right)
 =O\!\left(\frac1{\log n}\right).
\end{equation*}
The $BBB$ and quartic errors are $O_\Lambda(e^{3R}/n)$ and
$O_\Lambda(e^{4R}/n)$. After subtracting a common constant,
ordering terms in $(q-n)/n$ and $N_g/n$ contribute
$O_\Lambda(\log n/\sqrt n)$ by the variance and moment bounds.

At fixed $\Lambda$, local analyticity and the quadrature bound
$\sqrt{2J}$ give $\|V_d\|\le C_\Lambda b_\Lambda^d J^{d/2}$. The tail
$\sum_{d\ge5}g^{d/2-1}V_d$ has norm $O_\Lambda(g^{3/2}J^{5/2})$
and integrates to $O_\Lambda(n^{-5}\log n)$ along Eq.~\eqref{eq:sequence}.
The free spectrum has integer gaps. The normal-form
generator norms are $O_\Lambda(\sqrt g\,n^{3/2})$ and $O_\Lambda(gn^3)$.
Since $\|K_0\|=O_\Lambda(n)$, higher commutators integrate
to $O_\Lambda[(\epsilon n^4+\epsilon^2n^5)\log n]$. Including endpoint
errors $O_\Lambda(\epsilon n+\epsilon^2n^2)$ and embedding spectator
vacua by $\iota$ gives
\begin{equation}
 \inf_{\theta\in\mathbb R}
 \left\|\Psi_{\rm phys}(r)-e^{i\theta}\iota\Psi_{\rm ret}(r)\right\|
 \le e_n=O_\Lambda(1/\log n)
 \label{eq:em-transfer}
\end{equation}
in the free interaction picture on $[0,R]$, including the tail.

\emph{First crossing.} Partial trace gives $|P_M-P_s|\le2e_n$.
For any fixed $\delta>0$ take $x_{\rm end}>x_p+\delta$. Since
$\Phi_5(|d_n|^2)$ decreases strictly, for large $n$ the bounds
keep $P_M>1-p$ through $r_0+x_p-\delta$ and give
$P_M<1-p$ at $r_0+x_p+\delta$. This proves Eq.~\eqref{eq:qb}
without monotonicity of $P_M$.

Applying $Q_G^{1/2}$ to the state difference yields
$\langle Q_G\rangle_{\rm phys}\le 2\langle N_g\rangle_{\rm ret}+2Je_n^2$.
Since $\langle N_g\rangle_{\rm ret}=O(e^{2R})$, $L\hat E_G^{(0)}\le\Lambda Q_G$
and $EL\sim3n$, Eq.~\eqref{eq:physical-fraction} follows.

\emph{Boundary clock.} For quadratic parent energy $E_2$, the
normalization~\cite{Myers2011} and Eq.~\eqref{eq:qb} give
\begin{align}
 C_T&=\frac{3L^2}{\pi^3G},\quad
 \Ecal_2=\frac{E_2 L}{C_T}=\frac{3\pi^4\epsilon^2}{64},\label{eq:dictionary}\\
 \frac{T_{\rm QB}}L&\sim\frac{5\pi^4}{6\Ecal_2}
 \log\!\left(\frac{C_T\Ecal_2}{3}\right).\label{eq:cftclock}
\end{align}
Here $n=C_T\Ecal_2/3$ and $\mu L=3\Ecal_2/(10\pi^4)$ at band
center along Eq.~\eqref{eq:sequence} in the minimal model.

\begin{thebibliography}{99}


\bibitem{Bizon2011}
P. Bizo{\'n} and A. Rostworowski,
Weakly Turbulent Instability of Anti-de Sitter Spacetime,
\href{https://doi.org/10.1103/PhysRevLett.107.031102}{Phys. Rev. Lett. \textbf{107}, 031102 (2011)},
\href{https://arxiv.org/abs/1104.3702}{arXiv}.

\bibitem{Maliborski2013}
M. Maliborski and A. Rostworowski,
Time-Periodic Solutions in an Einstein AdS--Massless-Scalar-Field System,
\href{https://doi.org/10.1103/PhysRevLett.111.051102}{Phys. Rev. Lett. \textbf{111}, 051102 (2013)},
\href{https://arxiv.org/abs/1303.3186}{arXiv}.

\bibitem{Balasubramanian2014}
V. Balasubramanian, A. Buchel, S. R. Green, L. Lehner, and S. L. Liebling,
Holographic thermalization, stability of anti-de Sitter space, and the Fermi-Pasta-Ulam paradox,
\href{https://doi.org/10.1103/PhysRevLett.113.071601}{Phys. Rev. Lett. \textbf{113}, 071601 (2014)},
\href{https://arxiv.org/abs/1403.6471}{arXiv}.

\bibitem{FodorBreathers2015}
G. Fodor, P. Forg{\'a}cs, and P. Grandcl{\'e}ment,
Self-gravitating scalar breathers with a negative cosmological constant,
\href{https://doi.org/10.1103/PhysRevD.92.025036}{Phys. Rev. D \textbf{92}, 025036 (2015)},
\href{https://arxiv.org/abs/1503.07746}{arXiv}.

\bibitem{DeppeFrey2015}
N. Deppe and A. R. Frey,
Classes of stable initial data for massless and massive scalars in anti-de Sitter spacetime,
\href{https://doi.org/10.1007/JHEP12(2015)004}{JHEP \textbf{12} (2015), 004},
\href{https://arxiv.org/abs/1508.02709}{arXiv}.

\bibitem{DiasHorowitzSantos2012}
O. J. C. Dias, G. T. Horowitz, and J. E. Santos,
Gravitational turbulent instability of anti-de Sitter space,
\href{https://doi.org/10.1088/0264-9381/29/19/194002}{Class. Quantum Grav. \textbf{29}, 194002 (2012)},
\href{https://arxiv.org/abs/1109.1825}{arXiv}.

\bibitem{DiasSantos2016}
O. J. C. Dias and J. E. Santos,
AdS nonlinear instability: moving beyond spherical symmetry,
Class. Quantum Grav. \textbf{33}, 23LT01 (2016),
\href{https://arxiv.org/abs/1602.03890}{arXiv}.

\bibitem{Bantilan2017}
H. Bantilan, P. Figueras, M. Kunesch, and P. Romatschke,
Non-Spherically Symmetric Collapse in Asymptotically AdS Spacetimes,
\href{https://doi.org/10.1103/PhysRevLett.119.191103}{Phys. Rev. Lett. \textbf{119}, 191103 (2017)},
\href{https://arxiv.org/abs/1706.04199}{arXiv}.

\bibitem{Evnin2021}
O. Evnin,
Resonant Hamiltonian systems and weakly nonlinear dynamics in AdS spacetimes,
\href{https://doi.org/10.1088/1361-6382/ac1b46}{Class. Quantum Grav. \textbf{38}, 203001 (2021)},
\href{https://arxiv.org/abs/2104.09797}{arXiv}.

\bibitem{Bassett1997}
B. Bassett,
Preheating--gravitational-wave correspondence,
\href{https://doi.org/10.1103/PhysRevD.56.3439}{Phys. Rev. D \textbf{56}, 3439 (1997)}.

\bibitem{Lin:2015nda}
C.~Lin and M.~Sasaki,
``Resonant Primordial Gravitational Waves Amplification,''
Phys. Lett. B \textbf{752} (2016), 84-88
[arXiv:1504.01373 [astro-ph.CO]].

\bibitem{Cai:2020ovp}
Y.~F.~Cai, C.~Lin, B.~Wang and S.~F.~Yan,
``Sound speed resonance of the stochastic gravitational wave background,''
Phys. Rev. Lett. \textbf{126} (2021) no.7, 071303
[arXiv:2009.09833 [gr-qc]].

\bibitem{Cai2024}
Y.-F. Cai, G. Dom\`enech, A. Ganz, J. Jiang, C. Lin, and B. Wang,
Parametric resonance of gravitational waves in general scalar-tensor theories,
\href{https://doi.org/10.1088/1475-7516/2024/10/027}{JCAP \textbf{10} (2024), 027},
\href{https://arxiv.org/abs/2311.18546}{arXiv}.

\bibitem{Page2004}
D. N. Page,
Classical and quantum decay of oscillatons: Oscillating self-gravitating real scalar field solitons,
\href{https://doi.org/10.1103/PhysRevD.70.023002}{Phys. Rev. D \textbf{70}, 023002 (2004)},
\href{https://arxiv.org/abs/gr-qc/0310006}{arXiv}.

\bibitem{Nakayama2023}
K. Nakayama, F. Takahashi, and M. Yamada,
Quantum decay of scalar and vector boson stars and oscillons into gravitons,
\href{https://doi.org/10.1088/1475-7516/2023/08/058}{J. Cosmol. Astropart. Phys. \textbf{08} (2023), 058},
\href{https://arxiv.org/abs/2306.12961}{arXiv}.

\bibitem{Sabani2026}
L.~Sabani,
\href{https://the-center-of-gravity.com/documents/752/Master_Thesis_Project_LeartSabani.pdf}
{Listening to oscillatons: Gravitational wave scattering and resonant energy transfer},
M.Sc. thesis, University of Copenhagen (2026).

\bibitem{Pradhan2026}
A. Pradhan, J. Rayimbaev, M. Zeyauddin, and K. Ghaderi,
Floquet scattering of gravitational waves by oscillatons: Gauge invariant frequency conversion in the axial sector,
Commun. Theor. Phys. (2026), accepted manuscript online 30 November 2026,
\href{https://doi.org/10.1088/1572-9494/aec7ab}{doi:10.1088/1572-9494/aec7ab}.

\bibitem{Donoghue1994}
J. F. Donoghue,
General relativity as an effective field theory: The leading quantum corrections,
\href{https://doi.org/10.1103/PhysRevD.50.3874}{Phys. Rev. D \textbf{50}, 3874--3888 (1994)},
\href{https://arxiv.org/abs/gr-qc/9405057}{arXiv}.

\bibitem{Bose2017}
S. Bose, A. Mazumdar, G. W. Morley, H. Ulbricht, M. Toro{\v{s}},
M. Paternostro, A. A. Geraci, P. F. Barker, M. S. Kim, and G. Milburn,
Spin Entanglement Witness for Quantum Gravity,
\href{https://doi.org/10.1103/PhysRevLett.119.240401}{Phys. Rev. Lett. \textbf{119}, 240401 (2017)},
\href{https://arxiv.org/abs/1707.06050}{arXiv}.

\bibitem{MarlettoVedral2017}
C. Marletto and V. Vedral,
Gravitationally Induced Entanglement between Two Massive Particles is Sufficient Evidence of Quantum Effects in Gravity,
\href{https://doi.org/10.1103/PhysRevLett.119.240402}{Phys. Rev. Lett. \textbf{119}, 240402 (2017)},
\href{https://arxiv.org/abs/1707.06036}{arXiv}.


\bibitem{DiasSantos2013}
O. J. C. Dias and J. E. Santos,
Boundary Conditions for Kerr-AdS Perturbations,
\href{https://doi.org/10.1007/JHEP10(2013)156}{JHEP \textbf{10} (2013), 156},
\href{https://arxiv.org/abs/1302.1580}{arXiv}.

\bibitem{deHaro2001}
S. de Haro, K. Skenderis, and S. N. Solodukhin,
Holographic Reconstruction of Spacetime and Renormalization in the AdS/CFT Correspondence,
\href{https://doi.org/10.1007/s002200100381}{Commun. Math. Phys. \textbf{217}, 595--622 (2001)},
\href{https://arxiv.org/abs/hep-th/0002230}{arXiv}.

\bibitem{FodorForgacs2017}
G. Fodor and P. Forg{\'a}cs,
Anti-de Sitter geon families,
\href{https://doi.org/10.1103/PhysRevD.96.084027}{Phys. Rev. D \textbf{96}, 084027 (2017)},
\href{https://arxiv.org/abs/1708.09228}{arXiv}.

\bibitem{VardiAnglin2001}
A. Vardi and J. R. Anglin,
Bose-Einstein condensates beyond mean field theory: Quantum backreaction as decoherence,
\href{https://doi.org/10.1103/PhysRevLett.86.568}{Phys. Rev. Lett. \textbf{86}, 568 (2001)}.

\bibitem{KovtunZantedeschi2022}
A. Kovtun and M. Zantedeschi,
Breaking BEC: Quantum evolution of unstable condensates,
\href{https://doi.org/10.1103/PhysRevD.105.085019}{Phys. Rev. D \textbf{105}, 085019 (2022)},
\href{https://arxiv.org/abs/2008.02187}{arXiv}.

\bibitem{DvaliGomezZell2017}
G. Dvali, C. Gomez, and S. Zell,
Quantum break-time of de Sitter,
\href{https://doi.org/10.1088/1475-7516/2017/06/028}{JCAP \textbf{06} (2017), 028},
\href{https://arxiv.org/abs/1701.08776}{arXiv}.

\bibitem{MichelZell2023}
M. Michel and S. Zell,
The Timescales of Quantum Breaking,
\href{https://doi.org/10.1002/prop.202300163}{Fortschr. Phys. \textbf{71}, 2300163 (2023)},
\href{https://arxiv.org/abs/2306.09410}{arXiv}.

\bibitem{Chinni2024}
K. Chinni and N. Quesada,
Beyond the parametric approximation: Pump depletion, entanglement, and squeezing in macroscopic down-conversion,
\href{https://doi.org/10.1103/PhysRevA.110.013712}{Phys. Rev. A \textbf{110}, 013712 (2024)},
\href{https://arxiv.org/abs/2312.09239}{arXiv}.

\bibitem{Singh2026}
R. Singh and A. E. Teretenkov,
Generation of Schr\"odinger cat-like states via degenerate dual pump spontaneous four-wave mixing in a $\chi^{(3)}$ microring resonator (2026),
\href{https://arxiv.org/abs/2604.15275}{arXiv:2604.15275}.

\bibitem{Theriault2026}
R.~Th{\'e}riault and G.~Zahariade,
Runaway entanglement between a semiclassical background and parametrically-enhanced quantum fluctuations,
\href{https://doi.org/10.1103/8b49-r6sp}{Phys. Rev. D \textbf{114}, 125002 (2026)},
\href{https://arxiv.org/abs/2610.16389}{arXiv}.

\bibitem{Shojaei2026}
F. Shojaei Arani, B. Lamine, and J. Soda,
Cavity-QED Transducer of Gravitons (2026),
\href{https://arxiv.org/abs/2603.27687}{arXiv:2603.27687}.

\bibitem{Burgess2026}
C. P. Burgess, D. Dineen, R. Holman, and G. Kaplanek,
Tensor Catalyzed Decoherence of Primordial Scalar Fluctuations (2026),
\href{https://arxiv.org/abs/2607.22914}{arXiv:2607.22914}.

\bibitem{Myers2011}
R. C. Myers and A. Sinha,
Holographic c-theorems in arbitrary dimensions,
\href{https://doi.org/10.1007/JHEP01(2011)125}{JHEP \textbf{01} (2011), 125},
\href{https://arxiv.org/abs/1011.5819}{arXiv}.


\end{thebibliography}
\end{document}